# Severity, Tests, Confidence Intervals, and Power Intervals

Jose D. Perezgonzalez
Massey University (New Zealand)

## Abstract

This article serves both as a primer on Deborah Mayo's severe testing framework and as an extension of severity assessments using confidence procedures. Within statistical inference, severity captures a test’s probative capacity to rule out error: the more severe the test, the stronger the inferential warrant. Grounding statistical severity in Popperian falsificationism and modus tollens—and mapping Mayo’s severity requirements onto the test’s hypothesis, test outcome, and detached inductive inference—the paper progresses from a priori to post hoc severity assessments to warrant either the rejection of a hypothesis or its retention before advancing a full-fledged confidence procedure for research and practice that handles both seamlessly. This confidence procedure evaluates two-tailed confidence intervals to warrant claims outside the interval and pairs them with power intervals to warrant claims inside it. Supported by textual, tabular, and graphical representations, this integrated approach allows for inferences drawn from either error reduction or statistical power, extending severity assessments across parametric and nonparametric distributions while aiding study planning.

*Keywords*: Severity testing, confidence intervals, power intervals, statistical inference, falsificationism

# Severity, Tests, Confidence Intervals, and Power Intervals

Probability theory and its offspring, Statistics, have a combined history going back as far as the $17^{th}$ century (Gigerenzer et al., 1989). The interrelationship and discrepancies between *Fortuna*—randomness—and *Scientia*—knowledge—are nowadays mirrored in our current understanding and practice of both probability and statistics. The latter, for example, could be categorized into different bins, which automatically imparts particular flavors to the resulting categories. We often talk of descriptive statistics and of inferential statistics, of hypothesis testing and of estimation, of different testing approaches—such as those of Fisher, Neyman-Pearson, Bayes, and Jeffreys—and even of the claims that are warranted according to the different tests, such as regarding the probability of data given a hypothesis—when following a frequentist approach—or regarding the probability of a hypothesis given the data—when following a Bayesian approach.

Such a process of categorization not only increases identification and internal consistency within categories, but also forces artificial boundaries and exaggerated differences between categories (Travis & Aronson, 2018). As Mayo (2018) puts it, the present state is one of statistics wars, namely between frequentist and Bayesian practitioners. However, we could safely infer it goes further than just practitioners, as the categorization—thus, the warring—may also extend to the philosophical underpinnings of the statistical approaches involved, as we also have to contend with whether we seek confirmation of our theories (Carnap, 1962) or their falsification (Popper, 1962), and even whether the latter aligns with a Bayesian approach (e.g., Gelman & Shalizi, 2013) or a frequentist one (Mayo, 2018). Underlying these wars is a concern regarding whether statistical testing is reliable, and whether the subsequent inferences are warranted.

This article explores this underlying concern, in line with the philosophical framework developed by Mayo over the last four decades (e.g., Mayo, 1983, 1991, 1996; Mayo & Spanos, 2006, 2010), more recently so with her book *Statistical Inference as Severe Testing* (Mayo, 2018). The construct of severity testing stands for a procedure a researcher can use to falsify frequentist hypotheses—although there is nothing to impede it from becoming a broader philosophical approach that also serves to falsify Bayesian models (Gelman & Shalizi, 2013), even entire theories. While this article is a primer on Mayo’s severity construct in the frequentist realm, I sympathize with Gelman and reckon the unstated goal of advancing such a primer as a step toward using severity in line with Gelman’s Bayesian ideas—and even further, including Taleb’s use of falsification as a tool to get more acquainted with what our models and theories prevent us from learning, such as about extreme events and Black Swans (e.g., Taleb, 2005, 2010).

In the forthcoming arguments, I use three main principles as grounding references. A first grounding principle is that of falsification. According to Popper (e.g., 2002), science is demarcated from non-science by its capability to advance testable hypotheses and by its willingness to severely test them to falsification. This process accords with the logical procedure of reaching valid conclusions from sound premises by denying the consequent of a deductive syllogism (*modus tollens*). Popper’s ingenuity led him to propose provisional hypotheses ($H$) in lieu of the antecedent, derivable outcomes ($x$) in lieu of the consequent, and contradictory empirical findings (not-$x$) in lieu of the minor premise. Upon finding contradictory evidence, the provisional hypothesis gets falsified using such a reliable method.

Thus, if the hypothesis is true, we shall observe the expected outcomes; yet, upon finding contradictory evidence, we conclude that the hypothesis is not true (if $H$, then $x$; and not-$x$; thus, not-$H$).

The deductive rule is strictly falsificationist, and no valid conclusion arises when finding consistent data, on pain of committing the fallacy of affirming the consequent. Popper, however, would use the latter as corroboration for the hypothesis, arguing that the hypothesis has passed a severe test. Strictly speaking, finding $x$ is nothing new, as this is exactly what the major premise states (if $H$, then $x$), so concluding $H$ is both deductively invalid (a logical fallacy) and conceptually tautological (something we already knew). What Popper is reaching for is an inductive inference via a meta-assessment of the testing procedure: $H$ has not failed a severe test; thus, it must be true, or may be retained, or has not been falsified for the time being. Therefore, while *modus tollens* is the primary grounding principle for structuring the logic behind severity testing, it is possible to detach inductive corroboration from its conclusions.

The second grounding principle concerns the severity requirements needed to warrant claims. Mayo, following from Popper and Lakatos, provides two severity requirements: “for data to warrant a hypothesis $H$ requires not just that (S-1) $H$ agrees with the data ($H$ passes the test), but also (S-2) with high probability, $H$ would not have passed the test so well were $H$ false (Mayo, 2018, p. 92).” To align severity warrants with the deductive framework of *modus tollens*, however, these principles require both expansion and modification.

Let us begin by adding a third requirement: (S-3) *$H$ provides the test or contributes information to the test*. This requirement anchors the test to a hypothesis of interest, which forms the major premise of *modus tollens*. Because $H$ is the one under test—the one to be falsified or, if it survives, the one inferred to have passed the test—it must occupy the major premise and provide, or inform, the severe test. Moreover, the test also ought to be a stringent one, for one cannot possibly falsify $H$ unless it fails a test genuinely capable of upholding it if true.

Once $H$ is placed in the major premise, it becomes evident that Mayo’s original severity requirements govern the conclusion of the syllogism rather than the major premise; they tell us how to interpret the subsequent inference rather than how to set up the test. Accordingly, the remaining severity requirements need adjusting. Let us consider (S-2), which defines the space where testing occurs and corresponds to the minor premise of *modus tollens*. To remain consistent with falsificationism, it needs to be framed negatively: (S-2) *with high probability, $H$ would not have failed the test so badly were $H$ true*. While Mayo’s positive framing—of $H$ passing a severe test—is possible, such framing is consistent with falsificationism only when it denies a negative major premise, which is not the universal case, as I argue later.

Finally, we may keep (S-1) in simplified form, as it describes the resulting inference in the conclusion. Dropping the parenthetical clarification—which duplicates (S-2) and risks framing confusion—leaves it simply as: (S-1) *$H$ agrees with the data*. Three nuances follow. First, while the conclusion is deductively valid only when framed as a falsification of the antecedent in the major premise ($H$ is not true), a positive conclusion is possible when it denies a negative major premise, although—as indicated earlier—this is not the universal case. Second, because an alternative $H$ is not always specified, requirement (S-1) is not always present or applicable. Third, a positive inductive inference (not-$H$ is true, or alternative $H_1$ is accepted, or there is an effect) can still be detached to facilitate communication or model forming, although care is needed not to reify the inductive inference over the valid deductive conclusion.

Together, these three severity requirements mirror the structure and logic of *modus tollens* while preserving the core assumption that severity resides in the testing procedure rather than in the hypotheses themselves. However, as Mayo notes, procedural severity rubs off on the inference, making a hypothesis subjected to severe testing practically equivalent to a severely tested hypothesis.

Furthermore, Mayo’s formal exposition defines the severity function as a *post hoc* assessment of “the severity with which claim *C* passes test *T* with data *x*” (2018, p. 143). Reframing it through *modus tollens* and the three severity assessments above yields a falsificationist reading: *the severity with which claim not-H passes by virtue of hypothesis H failing severity test T with data x* [i.e., $\text{SEV}_{\text{noH}}$ (test *T*, outcome *x*, claim *H*)].

The third grounding principle is that severity testing can be placed on a manageable continuum running from no severity to high severity. We can repurpose Mayo’s constructs of weak and strong severity while widening the scale further to separate its inductive functions from the testing ones.

An essential feature of Mayo’s severity construct is that it is not merely about statistics (otherwise, it collapses back into routine significance testing and confidence intervals; Perezgonzalez et al., 2019). Rather, severity testing extends across the whole research process—what Mayo broadly terms ‘auditing’. Although this article does not delve into auditing per se, the forthcoming arguments assume that such methodological auditing has been carried out and that the entire procedure is stringent; only then may we defend an argument for statistical severity. This implies broadening Mayo’s weak and strong severity concepts to separate the procedures of falsification proper—centered on statistical tests—from inferences regarding the quality of such testing—resting on inductive meta-assessments. Four levels are therefore proposed:

- **BENT (bad evidence, no test)**. It captures those cases where severity testing is absent (regardless of the quality of the evidence) and encompasses Mayo’s original weak-severity point, that nothing has been made to rule out ways a claim may be false. It extends further to cover poor or compromised evidence (regardless of the quality of testing), including *post hoc* adjustments, *p*-hacking, *ad hoc* tuning, cherry-picking, and unethical practices.
- **Weak severity testing**. It opens a gradient within severity testing itself, accommodating designs with lower methodological stringency or unsurmountable practical constraints, such as exploratory research, pilot studies, observational designs, and the typically “noisier” environments of the psychological and social sciences.
- **Strong severity testing**. It marks the upper end of the testing continuum, reflecting stricter methodological and error control, such as corroboratory research, randomized controlled trials, higher sensitivity thresholds, etc.
- **CELO (convergent evidence, lift-off)**. It captures Mayo’s argument from coincidence. It encompasses not only repeated and convergent testing, but also meta-analysis, multi-method triangulation, replication pipelines, systematic literature reviews, etc.

The weak-to-strong severity anchors focus primarily on the testing procedure, aligning more closely with the falsificationist logic of *modus tollens*, whereas BENT and CELO function rather as meta-assessments of inferential soundness and of how much trust we should place in the resulting claims. Even so, BENT and CELO sit naturally at opposite ends of the severity spectrum, for no severity is warranted when no test is performed, when methods go unaudited, or when the evidence is tainted, while strong error probes, multiple testing, argumentation from coincidence, and error control are needed for inferential lift-off—which can even offset weaker severity in individual studies. Although the remainder of the article focuses on statistical severity testing, such focus only makes sense against the backdrop of moving away from BENT and toward CELO.

I have structured the article as a step-by-step progression through statistical severity testing, organized around two severe-test outcomes inferred from a *modus tollens* conclusion: whether a hypothesis fails a highly sensitive test or passes a high-powered one. Section 1 addresses severity assessments when testing a single hypothesis, represented by Fisher’s tests of significance. Section 2 covers testing involving two hypotheses, represented by Neyman-Pearson’s tests of acceptance. Finally, Section 3 explores advanced severity assessments with confidence procedures, including a heuristic that uses both tails of confidence intervals to warrant claims outside the interval, and the calculation of power intervals to warrant claims inside the interval.

## 1. Severity assessments warranting the rejection of hypotheses under test

In empirical research, we can never guarantee the complete truth of a hypothesis, so we work with probabilistic ones. We can nonetheless test the hypothesis with high severity, ensuring that the method will not lead to its rejection unless the hypothesis fails such a severe test. In statistical parlance, a test used to falsify a statistical null hypothesis is the typical setup of a test of significance à la Fisher (e.g., 1954, 1955). The test uses a standardized model suitable to the data at hand [e.g., $N(\mu, \sigma)$]; it is often informed by sample statistics rather than population parameters; it centers the model on a point null hypothesis [i.e., $N(0, \sigma)$]; and it sets a location at the tail of that model to serve as the level of significance for the test—the latter may be done formally or informally, *a priori* or *post hoc*, as a probability or as a critical value. The model serves to ascertain the tail probability of the data within that model ($p$-value), and the tail region serves to identify statistically significant results from which the following inference is possible: the null hypothesis has been falsified or is to be rejected with a low Type I error probability.

The technology of tests of significance is not restricted to Fisher’s approach, as we can observe the same technology in a Neyman-Pearson’s test of acceptance (e.g., 1933), as well as in Neyman’s confidence intervals (1935)—especially when these are used to test whether ‘$\mu = 0$’ falls outside the interval and would therefore be considered statistically significant.

If we take a bird’s-eye view of testing single hypotheses, we find some common properties regarding their testing and warranted inferences. On the one hand, because we have just the one hypothesis, *modus tollens* only allows for its rejection, so it is silent regarding which alternative hypothesis should take its place. While we may conclude that the data are inconsistent with a falsified hypothesis, the method does not allow us to identify the hypothesis such data are consistent with (if any). Thus, concluding not-$H$ may be warranted by *modus tollens*, yet rejecting the hypothesis under test in favor of an untested alternative is an inductive inference that goes beyond the logical conclusion and may not warrant that alternative hypothesis.

On the other hand, only two out of our three severity requirements apply: (S-3) applies because the single hypothesis is the one providing the test, so it is the one to appear in the major premise of the *modus tollens*; and (S-2) applies because, once the test is done, it gets parsed as follows: with high probability, $H$ would not have failed the test so badly were $H$ true. As for (S-1), it does not apply because there is only one distribution at play, so the observed data are predicated to be an extreme case at the tail of that distribution, not an inconsistent one. (Put differently, there is no explicit alternative hypothesis for the data to be more agreeable with, so we may reject the hypothesis under test for failing a severe test, but we cannot simply accept the observed data—or any other *post hoc* data point—as the alternative hypothesis that replaces it.)

Four severity assessments are possible when rejecting a tested single hypothesis: a severity assessment prior to carrying out the test; a *post hoc* assessment to gauge which higher-severity test the hypothesis has failed; a *post hoc* assessment to gauge which nearby hypotheses would also fail the same test; and the latter assessment in the context of confidence intervals.

## 1.1. A priori severity of the test posed by the nil model ($\text{SEV}_{T0}$)

The *a priori* severity of the test posed by a nil hypothesis is determined by its one-tailed sensitivity ($1 - \alpha$). Indeed, a typical test with a conventional significance level of 5%[1] already poses a substantial statistical hurdle to rejecting the nil hypothesis, as it will not reject the hypothesis whenever the observed result falls within the 95% probability density function below that significance threshold. Expressed differently, this test favors—or advantages the retention of—$H_0$; it is a severe test against the rejection of $H_0$. Thus,

$$\text{a priori SEV}_{\text{T0}} = 1 - \alpha \tag{1}$$

The underlying deductive reasoning is as follows: If $H_0$ is true, with severity determined by $T_0 = 1 - \alpha$, then we should observe results consistent with the probability distribution of such a test ($x_0 > \alpha$). Observing a research result not consistent with expectations (i.e., $x_0 < \alpha$) contradicts the consequent in the major premise; thus, we shall reject $H_0$ (conclude not-$H_0$) with the warrant of such a severe statistical test.

---

[1] To improve readability, I am going to be “fast and frugal” with threshold notations for significance and power. I will use percentages and the ‘=’ sign in all formulations and arguments, rather than shifting between percentages and probabilities, or between ‘=’ and ‘≤’ or ‘≥’ (unless otherwise specified). I trust the reader will be wary enough to adjust as needed, including adding enough decimal points to a hypothetical result just to tip it into significance or non-significance, depending on context.

If $H_{0(SEV\ 1 – α)}$, then $x_0 > α$
and $x_0 < α$
thus, not-$H_{0(SEV\ 1 – α)}$

Therefore, $H_0$ provides the test (its parameters and distribution), while its severity can be made weaker or stronger by selecting the stringency of its sensitivity (S-3). The observed statistic $x_0 < α$ stands for the falsificationist test, which, appropriately parsed, reads as: with high probability, $H_0$ would not have failed $T_0$ so badly were $H_0$ true (S-2). The valid deductive conclusion is not-$H_0$, the denial of the null hypothesis. Because there is no explicit alternative to take its place, (S-1) does not apply.

While we may conclude, following Fisher’s interjection, that “either an exceptionally rare chance has occurred, or the [null hypothesis] is not true” (1956, p. 39), we can always detach a more flexible and positive *post hoc* inference, which Mayo mostly does in her severity assessments. Thus, an inference to an effect can be warranted with severity by way of the null hypothesis ($H_0$) having failed severity test $T_0$ with data $x_0$ [i.e., $SEV_{noH0}$ (test $T_0$, outcome $x_0$, claim $H_0$)]. However, the inference and its practical importance escape the test, as they represent a meta-induction based on the null hypothesis failing, rather than such an effect being logically corroborated.

From (1) we may rest assured that the nil hypothesis has failed as severe a test as the one set *a priori* (e.g., a test with *a priori* $SEV_{T0} = 95\%$). Such assurance, however, carries little learning derived from our research data. The most we can learn is that our results are statistically significant and, thereby, that the hypothesis has failed a severe test (whose degree of severity we already knew beforehand). To learn more from the data at hand, we need to go beyond mere rejection of the nil hypothesis and examine statistical severity *post hoc*.

Before moving on, however, we ought to confront a key methodological issue. While (1) reads identically to the sensitivity of the test ($1 – α$), what matters is what it conveys. The significance-seeking researcher may specify (or not) the *a priori* significance level they seek to achieve—a target and a hope that will justify their findings. The severity tester, on the other hand, signals with it an attitude to move away from BENT and toward a stringent methodology culminating in the severe statistical test—there is a commitment to test with severity, not merely to seek statistical significance, and such severity extends to the entire methodology and any subsequent inferences. If the methods followed have not been severe, or if there is cherry-picking *post hoc*, the statistical results have little merit: statistical significance in itself does not warrant methodological severity.

## 1.2. A posteriori severity of the test failed by $H_0$ ($SEV_{T0}$)

Mayo concurs with Fisher in ascertaining that the learning possible from our research is tied to the probability of the observed data within the original model under test—the *p*-value obtained. She goes further, however, providing the mechanics for severity assessments *post hoc*. Mayo would use the *p*-value to ascertain the severity with which an alternative hypothesis ($M_1 ≥ M_0$) has passed a severe test—a claim that is reasonable *post hoc* because the observed result can be taken as the *de facto* alternative hypothesis that passed the test (not-$H_0 = M_1$). While analytically reasonable *post hoc*, no alternative hypothesis was used for the test proper; therefore, we shall retain our focus on the null model for ascertaining the following severity assessment: the *p*-value offers valuable information regarding the actual severity of the test that the prespecified nil hypothesis has failed with outcome $x_0$. Thus,

$$\text{SEV}_{T0} = 1 - p \tag{2}$$

The deductive argument behind (2) is similar to the argument behind (1), with only the following nuance provided by the minor premise: contrary evidence ($p$), if much smaller than the *a priori* threshold ($\alpha$), signals a more severe test (a roving $\alpha$) than stated *a priori*; thus, not only are research results inconsistent with the consequent, but they are more inconsistent than originally expected ($p << \alpha$).

If $H_{0(\text{SEV } 1 - \alpha)}$, then $x_0 > \alpha$
and $x_0 < p \ (<< \alpha)$
thus, not-$H_{0(\text{SEV } 1 - p)}$

In contrast to (1), we can now substantiate a more specific inference with (2). For example, with a significance test yielding $p = 0.01$, we can learn that, in the case at hand, the nil hypothesis has failed a test with severity as high as 99%. Thus, the inference that the nil hypothesis has failed a severe test ($\text{SEV}_{T0} = 99\%$) is warranted more strongly with assertion (2) than with assertion (1), even if the latter was justified by a test with an already satisfactorily high *a priori* severity (e.g., $\text{SEV}_{T0} = 95\%$). Indeed, (2) warrants a higher position on the severity scale than (1) does, making its consideration worthwhile as part of severity requirement (S-2) and any subsequent inference.

Another way of considering this—which makes Mayo’s severity construct philosophically different from Fisher’s use of the *p*-value as evidence against the nil hypothesis—is via the following counterfactual: had the *a priori* severity of the test been set at the 1% significance level (i.e., *a priori* $\text{SEV}_{T0} = 99\%$), the nil hypothesis would still have failed this more stringent test—favoring its retention—with the data at hand.

## 1.3. Warranted hypotheses upon rejecting $H_0$ ($\text{SEV}_{TM}$)

Despite Mayo’s forays into *post hoc* severity assessments, the knowledge we gain from simply assessing point hypotheses is both limited and already articulated by others (i.e., Fisher, Neyman and Pearson, Cohen, *inter alia*). These forays certainly provide a different interpretation of significance as a severity statement, yet that is seldom a novel contribution. The real contribution of Mayo’s philosophy emerges when we take the counterfactual discussed earlier and turn it on its head, as we shall see.

In the following discussion, I switch from referring to a point null hypothesis ($H_0$) to referring to a main hypothesis ($H_M$), which still uses a null model for testing, but is not necessarily bound to a nil hypothesis either philosophically or in practice (e.g., Mayo, 1983; also, the idea behind equivalence tests, e.g., Lakens, 2017). Therefore, while a point nil parameter is still used to ground the test, any subsequent inference expands to neighboring hypotheses ($H_{\mathrm{M}}$: $\mu = 0 + \gamma$), as appropriate.

The counterfactual presented earlier regarding the severity of the rejection of the nil hypothesis posed the following argument: had the a priori severity of the test been set at a level of significance equal to the observed $p$-value, the hypothesis would still have failed that more stringent test with the data at hand.

This counterfactual—and here lies Mayo’s clever insight—can be turned on its head to read as follows: if we were content to test the nil hypothesis at the *a priori* level of severity (e.g., $\mathrm{SEV}_{\mathrm{T0}} = 95\%$), we should be equally content to reject effect sizes larger than $\mu = 0$ that, had they been tested under identical conditions, would also have failed such a severe test. Thus, a statistically significant result not only signals that the hypothesis under test ($H_{\mathrm{M}}$: $\mu = 0$) has failed with severity, but also allows us to gauge which nearby hypotheses would have failed the same test ($H_{\mathrm{M}}$: $\mu = 0 + \gamma$). This *post hoc* assessment affords inferences regarding all those effect sizes whose rejection is warranted with equally high severity (i.e., effects that may serve as rejectable ‘null’ hypotheses).

$$\mathrm{SEV}_{\mathrm{TM}(0+\gamma)} = 1 - \alpha \tag{3}$$

The deductive argument is similar to that of (1), with the nuance of expanding the null hypothesis to cover the range of nearby hypotheses ($\mu = 0 + \gamma$) that would also have failed a comparable *a priori* $\mathrm{SEV}_{\mathrm{T0}}$.

If $\mathrm{H}_{\mathrm{M(SEV}\ 1 - \alpha)}$, then $\mathrm{x}_0 > \alpha$
and $\mathrm{x}_0 < \alpha$
thus, not-$\mathrm{H}_{\mathrm{M(SEV}\ 1 - \alpha)}$

While the actual test performed remains $T_0 = 1 - \alpha$, it carries with it the implicit allowance for the test to cover the range of hypotheses appearing within the limits of $\alpha$ and the $p$-value (thus, $T_{\mathrm{M}(0+\gamma)}$). We can gauge which hypotheses fail by means of a simple recourse: shifting the null distribution along the parameter space so that threshold $\alpha$ catches up with the $p$-value; the range of central parameters ($\gamma$) covered by such displacement indicates the range of null hypotheses ($H_{\mathrm{M}}$: $\mu = 0 + \gamma$) that would have failed the same test. There is no need to test those other effects individually, as the one test already provides sound information regarding which other hypotheses would equally fail. In essence, Mayo’s assessments allow us to kill more than one bird with the proverbial stone.

Overall, (3) warrants a higher severity to test $T_0$ than (1) does, as it informs us of equally rejectable hypotheses, making it likewise worthy of consideration as part of severity requirement (S-2)—meanwhile, any subsequent inference can be made with respect to the highest rejected null hypothesis ($H_0$: $\mu = 0 + \gamma$). With (3), we move up the scale from weak to strong severity to the same degree as we do with (2).

## 1.4. Warranted hypotheses outside confidence intervals ($SEV_{CI}$)

Significance tests and confidence intervals are but “two sides of the same [testing] coin” (Perezgonzalez, 2015a, p. 1), and Mayo has extended severity analyses to the use of confidence intervals (CIs), particularly in her recent book (Mayo, 2018). Indeed, a result that just clears the significance threshold in a test will also inform a comparable sensitive confidence interval that just excludes $H$: $\mu = 0$ from the interval. The only difference between the two is that the test is centered on $H_0$: $\mu = 0$, whereas the confidence interval is centered on the observed result (in a sense, one could say that a test of significance is no more than a confidence interval centered on $\mu = 0$).

Mayo uses one-tailed confidence intervals to gauge warranted and unwarranted claims with differing degrees of severity, akin to the approach discussed in Section 1.3. Notwithstanding this, CIs offer a platform for visualizing warranted and unwarranted claims with ease: any observation falling outside a one-tailed confidence interval is warranted with a severity equal to the sensitivity of the CI. Thus, a one-tailed 95% CI whose lower bound clears $\mu = 0$ not only signals that a claim of ‘no effect’ has failed a severe test, but also shows which other similar claims—those up to the lower bound—would likewise fail such a test. As with significance tests, the nominal inference is that the population parameter, as warranted by the confidence interval with the current data, is not smaller than $\mu = 0 + \gamma$—as Mayo would put it—or, from the perspective of the confidence interval, not smaller than $\bar{x}$ – MoE (its margin of error).

$$\text{SEV}_{\text{CI}} = \text{C} \tag{4}$$

where C denotes the coverage of the confidence interval. Namely, formula (4) is the extrapolation of formula (3) to the context of confidence intervals: the CI coverage doubles as the sensitivity of the test ($1 - \alpha$), and the corresponding CI bound is akin to the threshold $\alpha$. The deductive argument also mirrors that of (3), albeit extrapolating to the range of observations outside the confidence interval:

If $\text{H}_{\text{M(SEV CI)}}$, then $\text{x} > 1 - \text{C}$
and $\text{x} < 1 - \text{C}$
thus, not-$\text{H}_{\text{M(SEV CI)}}$

where $H_{\text{M}}$ denotes the hypotheses contained within the CI, $1 - \text{C}$ represents the bound of the CI, and not-$H_{\text{M}}$ refers to those hypotheses rejected by the procedure and, thus, lying outside the CI. The earlier severity constraints still apply: the observed data inform the confidence procedure and thus the test (S-3); and any data point (or plausible hypothesis) sitting outside the CI has failed such a severity test and can be rejected (S-2). Because there is no alternative $H$ providing a distribution with which rejected data might better accord, (S-1) does not apply.

Overall, using confidence intervals for severity assessments is more straightforward than using tests of significance, as the coverage of the CI offers a direct interpretation of the severity of the test, while the numerical and graphical visualizations of the CI show which effects (or plausible hypotheses)—all those outside the interval—have failed such a severe test.

## 2. Severity assessments warranting the retention of hypotheses under test

The retention of hypotheses—or their passing severe tests—seems, at first glance, a logical contradiction, given the falsificationist nature of *modus tollens*. Yet it is possible, and validly so, when we consider the allowances provided by a particular approach to testing: that of Neyman and Pearson.

The main methodological innovation that Neyman and Pearson (1933) brought to Fisher’s test of significance was to consider a precise alternative hypothesis in order to exercise greater control over the subsequent inference, particularly with regard to the possible acceptance of the hypothesis under test (i.e., the null, or nil, hypothesis; see also Perezgonzalez, 2015b).

The mathematical advances that Neyman and Pearson incorporated into statistical tests—point alternative hypothesis ($H_1$), beta ($\beta$), power ($1 - \beta$)—permit an inference regarding the retention of $H_0$ whenever we obtain a nonsignificant result and the *a priori* power of the test is high. In this case, the severity of the test is determined by the alternative hypothesis, which is the reason why we require such a point alternative [$H_1$; e.g., $N(3, \sigma)$].

Logically speaking, testing an alternative hypothesis against its own severe test ($T_1 = 1 - \beta$) is no different from testing a null hypothesis against its own severe test ($T_0 = 1 - \alpha$), as both yield a standard test of significance. Rather, the Neyman-Pearson’s test proper is carried out on $H_0$ rather than $H_1$, yet the mechanics of specifying $T_1$ allow for testing against $H_0$ being false upon observing a nonsignificant result—thus, the test simultaneously favors the retention of $H_1$ and the rejection of $H_0$ at once.

Despite the test being carried out on the distribution of the null hypothesis, the explicit alternative justifies starting with the denial of the hypothesis under test in the major premise of the *modus tollens*, as such a denial implicitly affirms the alternative hypothesis. The contrary evidence in the minor premise denies the earlier denial, which then justifies Mayo’s inference of ‘passing the test’ in the conclusion. In reality, the tested hypothesis passes the test only because the alternative hypothesis failed the test at the same time; and, given only two mutually exclusive hypotheses, denying the latter affirms the former. These mechanics should not be confused with logical corroboration, however: the conclusion takes the form of a contrapositive inversion, leading to epistemic upgrading via double-negation elimination—closer to an inverted litotes than to deductive warrant. Nevertheless, it can be detached as an inductive inference, as such an inference is consistent with the deductive conclusion.

Having two hypotheses also enables all three severity requirements to be fulfilled. Indeed, for the tested hypothesis to pass a severe test, not only does (S-1) the hypothesis agree with the data (i.e., provide a distribution under which the data can be located), but also (S-2) with high probability, the hypothesis would not have passed the test so well had it been false (or had the alternative hypothesis been true). Finally, the alternative hypothesis provides the test that the hypothesis under test passes (S-3).

Three severity assessments are possible when retaining the tested hypothesis: a severity assessment prior to carrying out the test; a *post hoc* assessment to gauge which higher-severity test the hypothesis has passed; and a *post hoc* assessment to gauge which nearby hypotheses would also pass the same test.

## 2.1. A priori severity of the test posed by the alternative model ($SEV_{T1}$)

The *a priori* severity of a test against the nil hypothesis is determined by the power of the alternative model (i.e., by $1 - \beta$, also one-tailed). For example, a test with 95% power poses the same substantial hurdle against retaining the nil hypothesis as the hurdle that a test with 95% sensitivity poses to the rejection of such a nil hypothesis. Because the test is conducted on $H_0$ rather than on $H_1$, we shall read (5) as the *a priori* severity of the test favoring the rejection of $H_0$—that is, the severity of the test against the retention of $H_0$.

$$\text{a priori } \mathrm{SEV}_{T1} = 1 - \beta \tag{5}$$

The deductive argument is rather cumbersome because it needs both to address the test provided by the alternative hypothesis and to acknowledge that the test is carried out on $H_0$. With statistical power controlled, the same test $T_0$ can inform us whether $H_0$ has failed severe $T_0$—in the case of a significant result, as discussed earlier—or whether $H_0$ has passed severe $T_1$—in the case of a nonsignificant result and a low Type II error.

$$\text{If not-}\mathrm{H}_{0(\mathrm{SEV}\ 1 - \beta)}\text{, then } (\mathrm{x}_0 < \alpha) \wedge (\mathrm{x}_0 > \beta)$$

$$\text{and } (\mathrm{x}_0 > \alpha) \wedge (\mathrm{x}_0 < \beta)$$

$$\text{thus, } \mathrm{H}_{0(\mathrm{SEV}\ 1 - \beta)}$$

Therefore, $H_1$ provides the test, whose severity can be managed by selecting the stringency of its power (S-3). However, because the test is conducted on $H_0$, the antecedent of the major premise becomes a negative statement (which is possible because it implies its contrapositive: if $H_1$ is true[2]). Furthermore, Mayo’s original severity requirements need to be explicitly addressed in the consequent of the syllogism and contradicted in the minor premise. Thus, for us to conclude that $H_0$ is true, both requirements apply: (S-2) with high probability, $H_0$ would not have passed $T_1$ so well were $H_0$ false (i.e., $H_0 < \beta$ passed $\mathrm{SEV}_{T1} = 1 - \beta$), and (S-1) $H_0$ agrees with the data (i.e., $x_0 > \alpha$ is consistent with $H_0$). Specifically, $H_0$ passes because it avoids making a Type I error—rejecting a true $H_0$—while minimizing making a Type II error—accepting a false $H_0$. The Neyman-Pearson test can do so because both $\alpha$ and $\beta$ lie at the same threshold, which makes achieving one also achieving the other. However, the need to specify both arises because the test relies on data $x_0$ on $T_0$: we can readily observe whether the result is nonsignificant, yet we still need to know the properties of $T_1$ in order to ascertain whether such a nonsignificant result is backed up by a sufficiently powerful test (i.e., a low Type II error).

[2] A negative antecedent is not possible with single hypotheses because a false hypothesis cannot possibly provide the probability space for the test. With two hypotheses, both probability density functions coexist in the same parameter space.

From (5) we may rest assured that the nil hypothesis has passed as severe a test as the one set *a priori* (e.g., a test with *a priori* $\text{SEV}_{T1} = 80\%$). Again, there is little learning from our data other than asserting that the result was statistically nonsignificant and the test against $H_0$ was sufficiently powerful. In order to learn more from the data at hand, we need to go beyond mere ‘retention’ of the nil hypothesis and examine power *post hoc*.

## 2.2. A posteriori severity of the test passed by $\text{H}_0$ ($\text{SEV}_{T1}$)

Mayo concurs with Cohen (1988) in ascertaining that the learning possible from retaining a hypothesis requires calculating the *post hoc* power of the observed result. This *post hoc* assessment allows us to gain valuable information regarding the actual severity of the test that the nil hypothesis has passed. Thus,

$$\text{SEV}_{T1} = 1 - \beta_{\text{post}} \tag{6}$$

The deductive argument is similar to (5) with the nuance—similar to (2)—that the *post hoc* Type II error ($\beta_{\text{post}}$) is much smaller than the threshold ($\beta$) and can be taken as evidence of a more severe test (a roving $\beta$) than originally planned; thus, the results are not only inconsistent with the consequent, but more inconsistent than originally stated.[3]

$$
\begin{gathered}
\text{If not-H}_{0(\text{SEV } 1 - \beta)}\text{, then } (x_0 < \alpha) \wedge (x_0 > \beta) \\
\text{and } (x_0 > \alpha) \wedge (x_0 < \beta_{\text{post}} \, (<< \beta)) \\
\text{thus, H}_{0(\text{SEV } 1 - \beta\text{post})}
\end{gathered}
$$

In contrast to (5), we can now substantiate a more specific inference with (6). For example, with a test returning $1 - \beta_{\text{post}} = 0.90$, we can learn that, in the case at hand, the nil hypothesis has passed a test with a severity as high as 90%. The inference that the nil hypothesis has passed a severe test ($\text{SEV}_{T1} = 90\%$) is warranted more strongly by assertion (6) than by assertion (5), even if the latter was based on a test with a satisfactorily high *a priori* severity (e.g., $\text{SEV}_{T1} = 80\%$). Therefore, (6) warrants a higher position on the severity scale than (5) does, making its consideration worthwhile as part of severity requirement (S-2) and any subsequent inference.

The counterfactual way of looking at $\text{SEV}_{T1}$ is as follows: had the *a priori* severity of the test been set at 90% power, the nil hypothesis would still have passed that more stringent test—favoring its rejection—with the data at hand.

[3] This applies equally to the significance level ($\alpha$), too. However, because only one suffices and because it is more appropriate for $\beta$ to take the testing role, I restrict the argument to $\beta_{\text{post}}$.

## 2.3. Warranted hypotheses upon accepting $H_0$ ($SEV_{TA}$)

The counterfactual regarding the severity of $T_1$ that $H_0$ has passed—had the *a priori* severity of the test been set at a level of power equal to *post hoc* power, the hypothesis would still have passed that more stringent test with the data at hand—can also be turned on its head to read as follows: if we were content to test against the nil hypothesis at the *a priori* level of power (e.g., $T_1 = 1 – \beta = 80\%$), we should be equally content to accept nearby effects smaller than the point alternative that, had they informed the test under identical conditions, would also have led to $H_M$ passing such a severe test. Thus, a nonsignificant and sufficiently powerful result not only signals that the hypothesis under test ($H_M$: $\mu = 0$) has passed with severity, but also allows us to gauge which other nearby hypotheses would have equally passed the same test ($T_A$: $\mu \neq 0 + \gamma$). This assessment affords inferences regarding all those effects whose retention is warranted with high severity (i.e., effects that may serve as acceptable ‘null’ hypotheses, $H_M$: $\mu = 0 + \gamma$).

$$\mathrm{SEV}_{\mathrm{TA}(\neq 0+\gamma)} = 1 - \beta \tag{7}$$

The deductive argument mirrors that of (5) and parallels the nuance in (3), albeit applied to all null hypotheses that equally pass severe $T_1$.

$$\text{If not-}\mathrm{H}_{\mathrm{M(SEV}\ 1-\beta)}\text{, then } (x_0 < \alpha) \wedge (x_0 > \beta)$$
$$\text{and } (x_0 > \alpha) \wedge (x_0 < \beta)$$
$$\text{thus, } \mathrm{H}_{\mathrm{M(SEV}\ 1-\beta)}$$

Therefore, (7) warrants a higher severity to test $T_1$ than (5) does, as it informs us of equally acceptable hypotheses, making it likewise worthy of consideration as part of severity requirement (S-2)—while any subsequent inference can be made with respect to the highest accepted null hypothesis ($H_0$: $\mu = 0 + \gamma$). With (7), we move up the scale from weak to strong severity to the same degree we do with (6).

# 3. Advanced severity assessments with confidence intervals

As discussed earlier, a test of significance is no more than a confidence interval centered on $\mu = 0$ or, from the CI perspective, the CI is akin to a test of significance on a single hypothesis informed by the observed result. This places CIs technically and inferentially closer to Fisher’s statistical approach and to the severity assessments warranting the rejection of hypotheses under test (Section 1).

Two advanced procedures are possible when using CIs for severity assessments, both of which are proposed below: on the one hand, a convenient heuristic for two-tailed severity assessments; on the other hand, a robust confidence procedure capable of delimiting explicit regions in the parameter space to provide the severe tests required to warrant the confidence interval itself.

First and foremost, of course, we want to use the confidence procedure to move away from BENT conditions and into using CIs as statistical tools for severity warrants and sound inferences. Therefore, our first opportunity to manage severity arises before we even begin our statistical analyses. Thus, I assume both Mayo’s philosophy of severity testing and her caveats—proper auditing, good methods, and so forth.

## 3.1. Assessing severity at both tails of confidence intervals

Severity assessments are always one-tailed; indeed, we could follow Mayo and ask for one-tailed CIs, then focus on the lower or upper bounds, depending on whether $\mu = 0$ sits outside the interval (i.e., a statistically significant result) or within the interval (i.e., a nonsignificant result), respectively. However, we can also go further and use a two-tailed CI for a more efficient inference, with the CI doubling as two one-tailed severity tests, as in (8). That is, we may use a 90% two-tailed CI in lieu of two one-tailed CIs with 95% severity each.

$$\text{SEV}_{\text{CI}} = 1 - ((1 - \text{C}) / 2) \tag{8}$$

With (8) we move away from one-tailed assessments of severity curves for discrete hypotheses to assessing severity at both ends of the confidence interval simultaneously. We can thus rule out with severity all values outside the interval—we falsify all (alternative) hypotheses that do not accord with the inference $H_{\text{M}}: \mu = \bar{x} \pm \text{MoE}$. We also gain a second opportunity to manage weak and strong severity by adjusting the coverage of the CI, since we may be content with 90% severity—which requires a narrower two-tail CI width of 80% rather than the 95% width used by default—or we may require a greater width to cover increasingly stringent severity requirements (e.g., *s*-values; Greenland, 2019).

Before proceeding further, however, let us detour briefly to examine whether the proposed heuristic stands up to testing via empirical replication of Mayo’s own severity assessments. Mayo (e.g., 1983, 2018) already hinted that, given the mathematical relationship between significance tests and confidence intervals, one-tailed CIs could likewise identify the hypotheses at their bounds for severity assessments. Although she has not advanced a proposal like the one described here, she does provide a multitude of test-based severity assessments that can serve to put such a proposal to the test. Accordingly, I have scouted as many of her severity assessments as possible, finding enough of them—whether in textual, graphical, or tabular form—in Mayo (1983, 2012, 2018), Mayo and Spanos (2006, 2011), and Spanos (2014).

Out of a total of 83 severity assessments collated, 80 assessments (96.4%) were replicated using the proposed CI heuristic at the decimal levels reported in those works. The three assessments not replicated were found in an earlier work by Mayo and Spanos (2006), in the section discussing significance and severity assessments under varying sample sizes. In that section, Mayo and Spanos did not clarify which standard deviation they were using; consequently, when plugging in the standard deviation used elsewhere in that article ($\sigma = 2$), the results did not replicate. However, a very similar set of assessments appears in Spanos (2014), in which only the effect size and the standard deviation differ. When substituting

Spanos’s (2014) standard deviation ($\sigma = 1$) and rounding the sample mean to one decimal place, two of the suspected assessments replicated at the reported decimal level. Mayo later confirmed (personal communication, September 16, 2021) that they had, indeed, accidentally switched those standard deviations and introduced errors into those severity assessments in the 2006 article. Therefore, with that acknowledgment in place, we infer that between 98.8% and 100% of Mayo’s and Spanos’s severity assessments replicated accurately at the reported decimal level. These findings are thus consistent with using two-tailed CIs as a sound heuristic for Mayo’s framework of severity testing.

Indeed, when we examine more closely how Mayo works out her severity assessments, we observe that this heuristic already appears in her testing background. Let us take an example from her work with standardized effects, and contrast similar effects ($z$) with opposite signs, as they mirror one another (2018, p. 197) (see Table 1). Mayo takes the observed result ($\bar{x} = 0.6$), treats it as the *de facto* alternative hypothesis ($H_1$), and then tests it against the CI bounds (as $H_0$)—akin to how the CI rejects any hypothesis outside the interval as having failed the test.

**Table 1**
Severity inferences from confidence intervals.

| z | $H_0$ | $\bar{x}$ | SEV | $\%CI_{(2t)}$ | $CI_B_L$ | $CI_B_U$ |
| --- | --- | --- | --- | --- | --- | --- |
| 1.0 | 0.4 | 0.6 | 84.0 | 68.0 | 0.401 | 0.799 |
| 0.5 | 0.5 | 0.6 | 69.0 | 38.0 | 0.495 | 0.705 |
| 0.0 | 0.6 | 0.6 | 50.0 | 0.00 | 0.600 | 0.600 |
| -0.5 | 0.7 | 0.6 | 31.0 | 38.0 | 0.495 | 0.705 |
| -1.0 | 0.8 | 0.6 | 16.0 | 68.0 | 0.401 | 0.799 |

*Notes: SEV = severity, %CI = CI coverage, $CI_B_L$ = CI lower bound, $CI_B_U$ = CI upper bound*

Mayo, however, tests only in the same direction, toward lower values in the probability space. Let us examine the warranted inferences: take the first test, $H_1$: $\mu = \bar{x} = 0.6 > H_0$: $\mu = 0.4$ ($z = 1.0$), which yields SEV = 84%. Mayo concludes that “the severe tester takes the outcome as a good indication of $\mu \geq [0.4]$” (2018, p. 197). Indeed, we can see that, given the direction of testing, severity increases as we move lower down the probability space and away from the observed result.

What does our procedure do? When we use the two-tailed CI corresponding to that level of severity (a 68% CI), the CI’s lower bound captures the corresponding effect ($B_L = 0.401$ ), so we likewise infer that the population mean is not smaller than $\mu = 0.4$, warranted with 84% SEV—and that smaller values will be more strongly warranted the further out they lie in the parameter space.

Let us now compare with its mirror $z$-value. Take the last test, $H_1$: $\mu = \bar{x} = 0.6 > H_0$: $\mu = 0.8$ ($z = -1.0$), which yields SEV = 16% (the exact complement of the severity of positive $z$). Mayo concludes that “our observed $\bar{x}$ is terrible grounds to suppose $\mu$ must exceed [0.8]. If anything, we’re starting to get an indication that $\mu < [0.8]$!” (2018, p. 197). Because of her directional testing, effect sizes larger than the observed result decrease in severity as we move higher up the parameter space and away from the observed result.

What can we infer using our two-tailed CI heuristic? When comparing against the 68% CI, we now cross over to the upper bound, which also captures the corresponding effect ($B_U = 0.799$); thus, we likewise infer that the population mean is not larger than $\mu = 0.8$, warranted with 84% SEV—and that larger values will be more strongly warranted the further out they lie in the parameter space. We therefore reach the same inferences when testing outward from the CI as Mayo reaches when testing unidirectionally against the observed result: the population mean is neither smaller nor larger than the confidence interval bounds. The CI interpretation is more intuitive, though.

## 3.2. Confidence intervals as severity procedures warranting rejection

The main caveat with confidence intervals is that they are a procedure for calculating plausible population parameters consistent with sample statistics given certain error constraints. Thus, the observed result is not the hypothesis under test—even if it could be one of the plausible candidates—which makes the entire CI—as the estimator—more relevant for inferential purposes than any of the hypotheses it may contain. It also makes CIs more informative than tests, as an interval provides a range of plausible main hypotheses ($H_{\mathrm{M}} = \bar{x} \pm \mathrm{MoE}$) rather than merely testing the single point we have observed ($H_0 = \bar{x}$). Inferentially speaking, therefore, we are better off treating the CI as a region in the parameter space than fishing for a particular hypothesis within the interval.

Moving to severity assessments with CIs allows for a more nuanced and flexible approach to statistical inference. On the one hand, we can move away from treating data points as realized hypotheses: the sample statistic is simply the statistic used to estimate the population parameter. On the other hand, we need not claim that data points inside or outside the interval represent hypotheses of particular significance, thereby moving away from using CIs as mere tests of significance against a null hypothesis. For example, our research may require sizable effects; consequently, we may be more interested in observing that small effects are excluded from the interval than in assessing where $\mu = 0$ lies. Thus, it is the CI itself and the severity it entails that matter, rather than any particular hypothesis within or outside the interval *per se*.

$$\mathrm{SEV}_{\mathrm{CI}} = 1 - \alpha \tag{9}$$

$$\begin{gathered}
\text{If } \mathrm{CI}_{(\mathrm{SEV}\ 1 - \alpha)}, \text{ then } \mathrm{x} > \alpha \\
\text{and } \mathrm{x} < \alpha \\
\text{thus, not-}\mathrm{CI}_{(\mathrm{SEV}\ 1 - \alpha)}
\end{gathered}$$

While (9) is not a novel proposition, with it we signal a shift away from treating CIs merely as hypothesis tests and toward using them as inferential tools across a continuum of data points within a parameter space informed by the observed data. We move away from (4)—assessing rejected hypotheses severely via the confidence procedure ($H_{\mathrm{M(SEV\ CI)}}$)—to inferring the severity that the interval itself carries ($CI_{(SEV\ 1 - \alpha)}$) with respect to rejecting data points outside the interval.

Using CIs in this way enables us to interpret both upper and lower claims that have failed the test with severity with the observed data (i.e., all claims lying outside the interval). More importantly, we need not tie ourselves in knots over where $H_0$: $\mu = 0$ falls during interpretation. Indeed, this procedure allows us to bypass the conundrum of statistical significance altogether, as significance becomes largely irrelevant ($\mu = 0$ is neither more nor less than another plausible value along the same continuum of alternative hypotheses; some inferences may rule out $\mu = 0$ with severity, just as a statistically significant test would do, whereas others may not rule out $\mu = 0$ yet may still rule out smaller effects, such as $\mu = -1$, or $\mu = -2$). Furthermore, because CIs allow us to work with unstandardized effects, there will often be no $\mu = 0$ benchmark to seek out, helping us distance ourselves still further from basic tests of significance. *Post hoc* assessments of data points (as plausible hypotheses rather than realized ones) become more intuitive and informative as well.

## 3.3. Power intervals as severity procedures warranting acceptance

The CI remains akin to a test of a single region in the probability space ($H_M = \bar{x} \pm MoE$), thus its inferences are limited to those discussed in Section 1. As such, there is no explicit alternative region to provide a severe test against the confidence interval. Without an alternative probability distribution, severity requirement (S-2) remains inconclusive because we cannot ascertain the probability with which the confidence interval would have passed a severe test; the most we may claim is that the CI is somewhat inconsistent with those regions outside the interval, but not by how much (unless we resort to severity curves *post hoc* for particular pairs of hypotheses, as Mayo does).

Let us put this into perspective: a medical test may help us warrant the claim that a patient is ill whenever they score outside a range of values considered ‘healthy’—we infer illness because they failed the healthy test. Yet scoring inside the interval cannot warrant the claim the patient is healthy, because the score may still be probable under an external hypothesis of ‘illness’ of which we are unaware. Let us step back to capture a bird’s-eye view of the entire parameter space: scoring outside the CI warrants the claim that the patient is ill, whereas there is no warrant for any claims that a patient scoring inside the CI is either healthy, or is no longer ill, or has recovered their health. Ideally, we would have nonoverlapping CIs both for healthy and ill states; lacking the latter, however, it is still possible to warrant the healthy hypothesis—the actual CI—given the data at hand. To do so, we require a region in the parameter space that acts as the alternative test, with sufficient power to warrant the known CI. Indeed, a full-fledged confidence procedure itself can provide such alternative space.

Take the data points at the bounds of the interval—those data points that separate the inside of the interval from the outside—and treat them as the alternative hypotheses for each of the corresponding bounds. Let us focus on one tail, for simplicity: its power against the CI, as a region in the parameter space, would be exactly 50%. We can thus infer, following the logic of a coin toss, that the CI has a corresponding Type II error of being true, and that this Type II error will decrease the further away we move from the bound. We also know the distance between the bound and the sample mean, which equals one margin of error (MoE).

Therefore, we can infer that an additional MoE further away from the bound marks the point in the probability space that begins to warrant, with severity akin to $1 - \beta$, the entirety of the CI itself. Let us call this nascent region, extending from that point outward to infinity, a Power Interval (or PI), one per tail. We now have the required power intervals to ascertain the severity of CIs, as follows:

$$
\begin{gathered}
\text{PI}_\text{L} = [-\infty, \text{B}_\text{L} - \text{MoE}_\text{L}] \\
\text{PI}_\text{U} = [\text{B}_\text{U} + \text{MoE}_\text{U}, \infty] \\
\\
\text{PI} = \text{Bound} \pm \text{MoE} \\
\\
\text{SEV}_\text{PI} = 1 - \beta
\end{gathered}
\tag{10}
$$

where $\text{PI}_\text{L}$ is the start of the power interval at the lower end of the parameter space, $\text{PI}_\text{U}$ is the start of the power interval at the upper end of the parameter space, $\text{B}_\text{L}$ and $\text{B}_\text{U}$ are the lower and upper bounds of the confidence interval, and $\text{MoE}_\text{L}$ and $\text{MoE}_\text{U}$ are the lower and upper margins of error—which, in asymmetric distributions, may differ for each bound. (Because each power interval extends to infinity, we may simply indicate their starting bounds, which reduces (10) to the catch-all formula: $\text{PI} = \text{Bound} \pm \text{MoE}$.)

One notable feature of power intervals calculated as in (10) is that, because they are derived from the same statistics used to generate the CI, they are determined by procedure rather than by researcher judgment. They also ‘inherit’ the same (one-tailed) severity as the corresponding CI possesses ($\text{SEV}_\text{PI} = 1 - \beta = \text{SEV}_\text{CI} = 1 - \alpha$), so there is no need for additional calculations beyond adding or subtracting an extra margin of safety. With power intervals in place, we now possess the full capacity to manage the severity of the entire confidence procedure, covering both the region outside the CI—strongly warranted by the CI—and the region inside the CI—strongly warranted by the PI.

As occurs with (9), the *modus tollens* evaluates claims concerning regions in the parameter space rather than claims concerning individual hypotheses inside or outside those regions. And as occurs with (7), the two regions contribute information ($\alpha$, $\beta$) to the test simultaneously, located at each of the corresponding CI bounds:

$$
\begin{gathered}
\text{If not-CI}_{(\text{SEV } 1 - \beta)}\text{, then } (\text{x} < \alpha) \wedge (\text{x} > \beta) \\
\text{and } (\text{x} > \alpha) \wedge (\text{x} < \beta) \\
\text{thus, CI}_{(\text{SEV } 1 - \beta)}
\end{gathered}
$$

Thus, the confidence procedure provides the PI test (S-3), and we can now subject the confidence interval to a severe test $T_\text{PI} = 1 - \beta$, against which to evaluate the regions the CI is warranted against with strong severity (S-2), so that we may infer the CI agrees with any data points or hypotheses contained within itself (S-1).

The main statistical implication of the proposal is that the same confidence procedure helps partition the parameter space into regions with different degrees and sources of warranties. The CI warrants, with $SEV_{CI}$ (9), that the regions beyond the interval bounds are falsified with severity by the confidence interval. The PI regions—lying further out in the parameter space—warrant, with $SEV_{PI}$ (10), the standing of the CI (against those outer regions). The intermediate regions lying between the CI bounds and PI bounds may warrant the standing of the CI rather weakly—with severity greater than 50% but lower than $SEV_{PI}$—and may therefore be set aside as severity measures because of their weak warranties (or, for more nuanced assessments, may be evaluated using Mayo’s severity curves).

The main inferential implication is that we are now able to disambiguate clearly, and answer severely, two related yet distinct questions: what the CI—as an empirical-based estimator—warrants with low Type I error, and what inferences the CI may explain with low Type II error. Let us parse such disambiguation using the earlier health perspective: ‘What is a healthy body temperature?’ and ‘Am I ill?’ are questions tied to the reliability of the procedure; both can be answered with a reliable thermometer, plus sound sampling in the former case, and with an inference by exclusion from the healthy range in the second. Those questions differ from ‘Is my body temperature normal?’ and ‘Has this patient recovered?’, which require an inference to specific hypotheses; these cannot simply be answered with the reliable procedure—which is still needed to control Type I error—but in reference to external benchmarks—the implied ‘illness’ and ‘recovery-from-illness’ hypotheses—to control Type II errors.

Table 2 presents another sample of Mayo’s tests, this time formatted in a way that closely resembles unstandardized effects (2018, p. 145). Mayo provides the values for $H_0$, $\bar{x} = H_1$, and severity; I supplement these with details on the MoE, CI bounds, and PI bounds. Take, for example, test 3, $H_1$: $\mu = \bar{x} = 153 > H_0$: $\mu = 151$, which yields SEV = 97%. We may infer, with 97% $SEV_{CI}$ (94% CI), that the population mean is not lower than roughly $\mu = 151$—just as Mayo does. However, we can now also infer, albeit with weak warrant (50%), that the population mean lies somewhere between $\mu = 151$ and $\mu = 155$; and strongly warrant, with 97% $SEV_{PI}$, that the population mean is not smaller than $\mu = 149$ or higher than $\mu = 157$.

**Table 2**
Severity inferences from confidence intervals and power intervals.

| $H_0$ | $\bar{x}$ | SEV | $\%CI_{(2t)}$ | MoE | $CI_B_L$ | $CI_B_U$ | $PI_L$ | $PI_U$ |
|---|---|---|---|---|---|---|---|---|
| 149 | 153 | 99.99 | 99.98 | 3.791 | 149.209 | 156.791 | 145.418 | 160.582 |
| 150 | 153 | 99.90 | 99.80 | 3.090 | 149.910 | 156.090 | 146.820 | 159.180 |
| 151 | 153 | 97.00 | 94.00 | 1.881 | 151.119 | 154.881 | 149.238 | 156.762 |
| 152 | 153 | 84.00 | 68.00 | 1.405 | 151.595 | 154.405 | 150.190 | 155.810 |

*Notes: SEV = severity, %CI = CI coverage, MoE = margin of error, $CI_B_L$ = CI lower bound, $CI_B_U$ = CI upper bound, $PI_L$ = lower power interval, $PI_U$ = upper power interval*

One punctilious note before proceeding: the PI is not merely a wider CI. The CI region is generated from observed data to estimate the range of plausible hypotheses for the population parameter. While the CI is reliable as such a procedure (assuming proper use) and can warrant with severity the ‘falsity’ of any data points or hypotheses lying outside the interval (up to the selected coverage level), it cannot warrant any of the data points inside the CI. The CI simply answers the question: given the data, which hypotheses can we reject as plausible population parameters?

We can, however, use the confidence interval for severity assessments *post hoc* by adjusting CI coverage as in (8), which facilitates substantiating alternative severity inferences, as Mayo does and as it was demonstrated in Section 3.1. However, this *post hoc* use differs from warranting the CI itself—or any hypotheses within it—which the CI cannot achieve merely by widening its coverage. Indeed, using the CI *post hoc* in this way answers a different question: given a hypothesis, which nearby hypotheses can we reject with this procedure, and with what probability or severity?

The PI regions, on the other hand, do warrant the CI and its contents, yet they remain dependent on the CI’s bounds and margins of error. Consequently, widening or narrowing a CI widens or shortens the corresponding PIs without altering the severity with which the CI is warranted—put differently, a wider or narrower CI does not change the power at its bounds, which always remains at 50%. PIs act as alternative regions that supply power to infer that the CI and its contents are warranted via exclusion from those regions—that is, by falsifying the CI as belonging to those regions; or, put differently, showing that data points inside the CI are unlikely to be extreme outcomes accounted for by plausible parameters in the PIs.

### 3.4. Presentation of severity in confidence procedures

The subdivision of the parameter space as described above calls for expanded numerical and graphical representations of the entire confidence procedure, to seamlessly accommodate both confidence intervals and power intervals. Table 2 shows how CI bounds and PI bounds can be tabulated side by side with ease. As for in-text presentation, they benefit from incorporating confidence intervals and severity assessments without overcrowding. The following notation may suffice:

$$\bar{x} = 153 \; [94\% \text{ CI: } \text{SEV}_{\text{CI97}} \; \{151.119, 154.881\}, \; \text{SEV}_{\text{PI97}} \; \{149.238, 156.762\}]$$

where the %CI indicates the coverage of the confidence interval, and the SEV labels signal the severities of the CI and the PI together with their respective bounds. Because both the CI and $\text{SEV}_{\text{CI}}$ share the same bounds (differing only in their coverage), we can subsume the CI bounds within the $\text{SEV}_{\text{CI}}$ brace to avoid redundancy. $\text{SEV}_{\text{PI}}$ marks the bounds where strong power starts, extending outward to infinity (alternatively, the boundary where the weak-power regions end).

A basic graphical representation would simply extend the solid line of a conventional CI with dashed lines covering the region up to the bounds where strongly warranted power begins. This graph may be more useful in typical research reporting, for simplicity or space-saving purposes (Fig. 1A, also Fig. 2). From such a graph, we shall infer that all data points (or hypotheses) outside the CI are severely rejected by the CI; we shall also infer that the CI is severely warranted against the regions extending outward beyond the dashed lines (typically left as blank space); and we shall either withhold judgment or cautiously infer that the CI is weakly warranted against any data points (or hypotheses) within the regions covered by the dashed lines.

More complex graphs may be used as heuristics to facilitate understanding or communication, similar to Cumming’s cat’s-eye graphs (2012). Unlike Cumming, however, the probability curves cover the regions of weak power, not the CI itself; half-probability curves suffice, with mirror versions of the same graphs available for more striking visuals. Two main graphical heuristics seem particularly helpful.

The first graphical heuristic superimposes the probability curves with their widest profile at the CI bounds, tapering away toward the PI bounds. These are Eira’s Graph (EG, or Tower Bridge Graph, Fig. 1B, also Fig. 3)—and its mirror version, the Kisses Graph (KG, or Reflected Tower Bridge Graph, Fig. 1C, also Fig. 5). This heuristic gives visual precedence to the CI region as the estimator, which appears as boxed-up within its bounds—consistent with frequentist estimation—while the outward tapering of the curves suggests a progressive reduction in Type II error as me move away from the CI bounds. This set of graphs may be more intuitive when emphasizing learning from empirical data, making inferences directly warranted by such learning by exclusion from the CI, and when making inferences about the plausible population parameters contained within CIs by arguing from a reduction in Type II error.

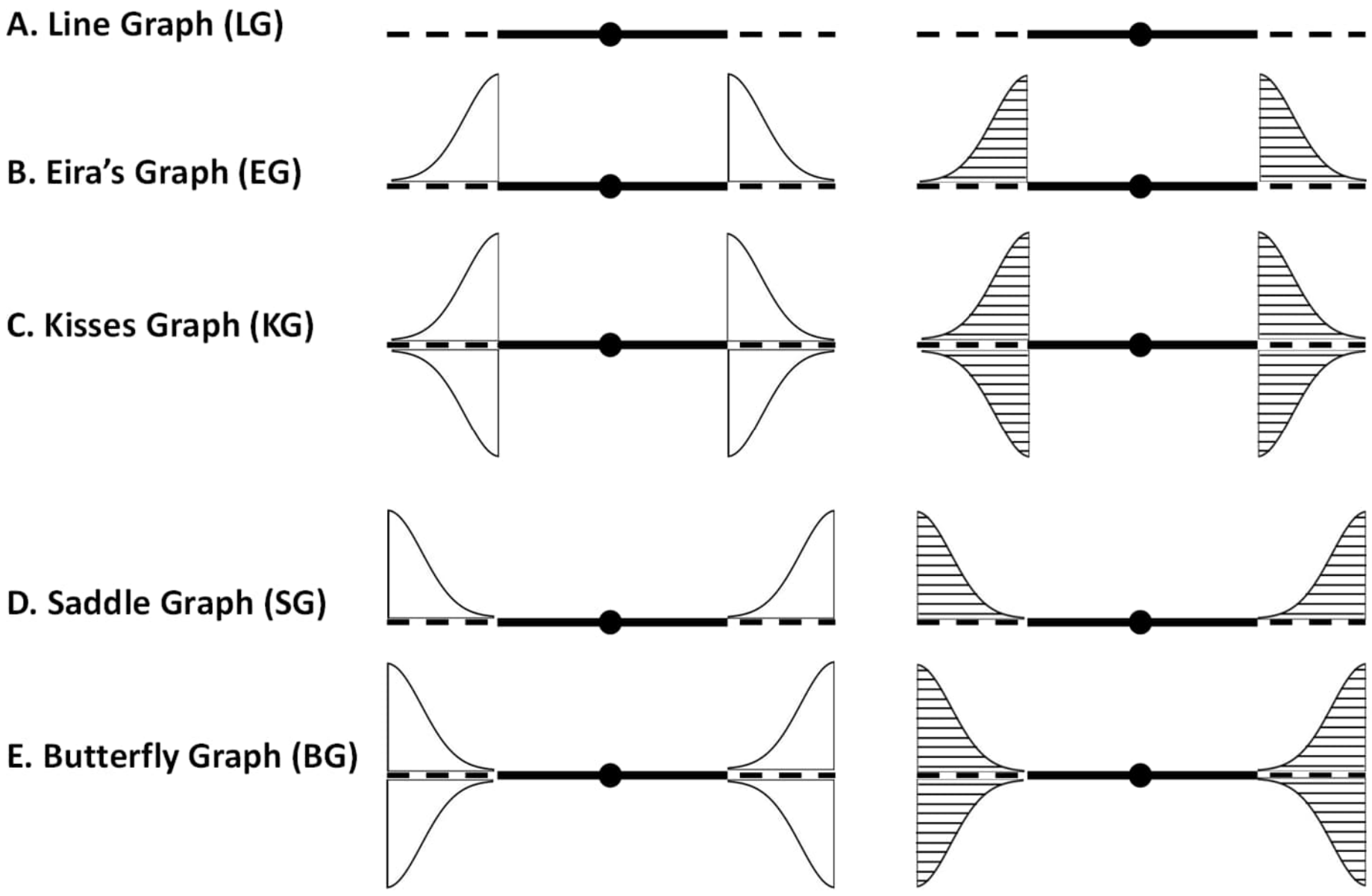

**Fig. 1.** Graphical alternatives for representing CIs and PIs.

The second heuristic superimposes the probability curves with their widest profile at the PI bounds, tapering inward toward the CI bounds. These are the Saddle Graph (SG, or Golden Gate Bridge Graph, Fig. 1D, also Fig. 4)—and its mirror version, the Butterfly Graph (BG, or Reflected Golden Gate Bridge Graph, Fig. 1E, also Fig. 6). This version gives maximum contrast to the PI regions as warrantors against the CI, the tapering curves emphasizing the progressive reduction in power as we move inward toward the CI bounds. This set of graphs may be more intuitive when emphasizing hypotheses in the parameter space against which the CI is warranted by exclusion, as well as when making inferences regarding plausible population parameters contained within CIs by arguing from an increase in power.

## 3.5. Severity assessments in practical environments

The partitioning of the parameter space into CIs and PIs offers inferential capabilities beyond academic research and scientific publications, extending into more practical settings. Let us illustrate by repurposing another of Mayo’s examples: a water-plant accident requiring repair of the cooling system, where a safe state was defined as $H_0 \leq 150^o$ F and a catastrophic state as $H_1 \geq 153^o$ F (2018, p. 142). Let us make monitoring automatic, with highly sensitive probes continuously measuring water temperature and feeding data back to a computer for processing. The computer samples 100 probes at random at regular intervals, with each sampling distribution known to follow the normal distribution [$N(\mu, 1)$, $n = 100$]. The system runs largely unmonitored, with an alarm set to trigger if the catastrophic threshold is breached, causing an immediate shutdown of the entire plant.

Let us also make this an extraordinary day, with maintenance personnel already working on a valve that requires replacement. Several constraints must be observed: first, the cooling system must be stopped in the interim, as the replacement valve is susceptible to malfunction if exposed to temperatures below $151^o$ F during installation; second, an automatic plant shutdown must be avoided, so a backup tank of supercooled water is available for rapid injection should the water become too hot; third, the maintenance crew requires as much time as possible to work, so maximum leeway between the two temperature limits is needed for efficient execution. Jack is assigned to monitor the water temperature on the display and warn the maintenance team when the water may become too hot—risking a system shutdown—or too cold—risking damage to the valve. He is also tasked with giving the maintenance crew as much leeway as possible between those two thresholds so they can carry out the work without unnecessary delay.

Suppose Jack checks the monitor and notices that the computer displays both a 95% confidence interval for the current water temperature (yielding a one-tailed $SEV_{CI}$ = 97.5%) and a power interval marking the boundaries between strong and weak inferences warranted by such measurements ($SEV_{PI}$ = 97.5%, Fig. 2). To which of those two intervals should Jack attend?

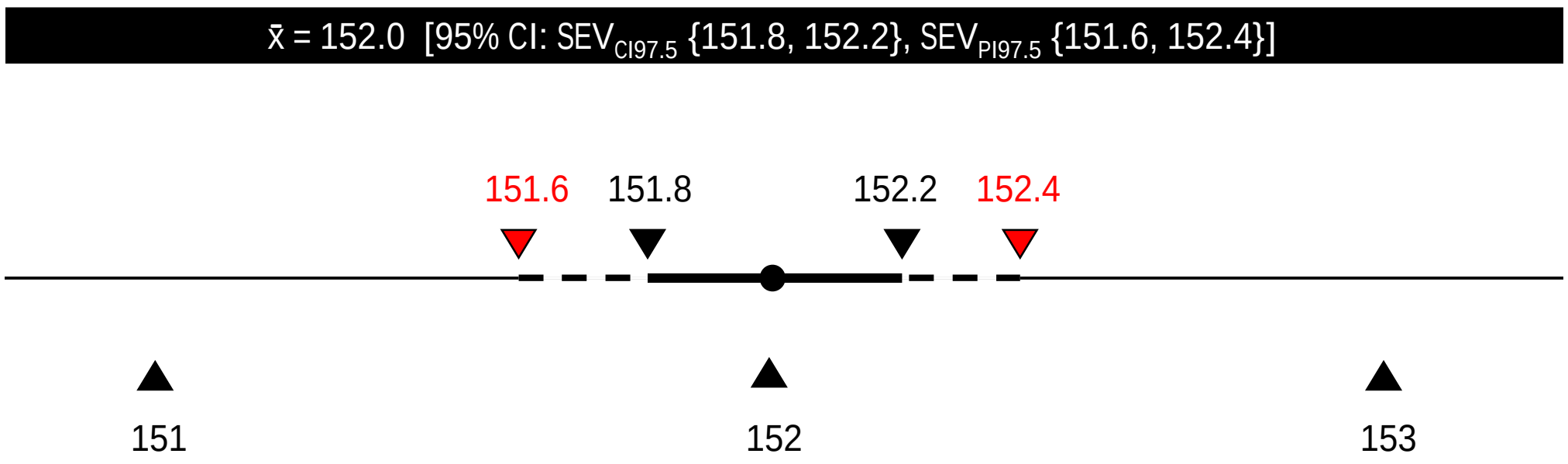

**Fig. 2.** Full confidence procedure display with CI (inner range) and PI (outer range).

Notice that although a particular reading may show $\bar{x} = 152.9$, attending to the sample mean as the primary indicator is misleading: Jack would risk the probe registering—whether in error or not—up to $153.0^o$ F or $153.1^o$ F (Fig. 3A), thereby triggering a plant shutdown ($\bar{x} = 152.9$ [95% CI: $SEV_{CI97.5}$ {152.7, 153.1}, $SEV_{PI97.5}$ {152.5, 153.3}]). That is, given the MoE, the CI may display $\bar{x} = 152.9^o$ F even when the true water temperature is as high as $153.1^o$ F; the next sampling round will most likely revert closer to the true temperature and trip the alarm. Consequently, it is prudent for Jack to attend to the upper bound of the CI and warn the maintenance crew once such a bound is about to breach that threshold (e.g., when the display shows $\bar{x} = 152.7$ [95% CI: $SEV_{CI97.5}$ {152.5, 152.9}, $SEV_{PI97.5}$ {152.3, 153.1}]—Fig. 3B).

Were Jack to attend to the power interval instead, he would warn the crew to halt work and inject cold water when the true water temperature may be no higher than $152.7^o$ F ($\bar{x} = 152.5$ [95% CI: $SEV_{CI97.5}$ {152.3, 152.7}, $SEV_{PI97.5}$ {152.1, 152.9}]—Fig. 3C). Thus, attending to the sensitivity of the probing procedure and its margin of error—the inner confidence interval—maximizes working time while also preventing the probing procedure from registering a false positive and triggering a plant shutdown.

This works because the concern is the real-world temperature, an empirical variable the probe is best suited to measure within its Type I error capabilities. Subsequent inferences dependent on such real-world measurements can be detached reliably: the current temperature is neither higher nor lower than what the CI displays.

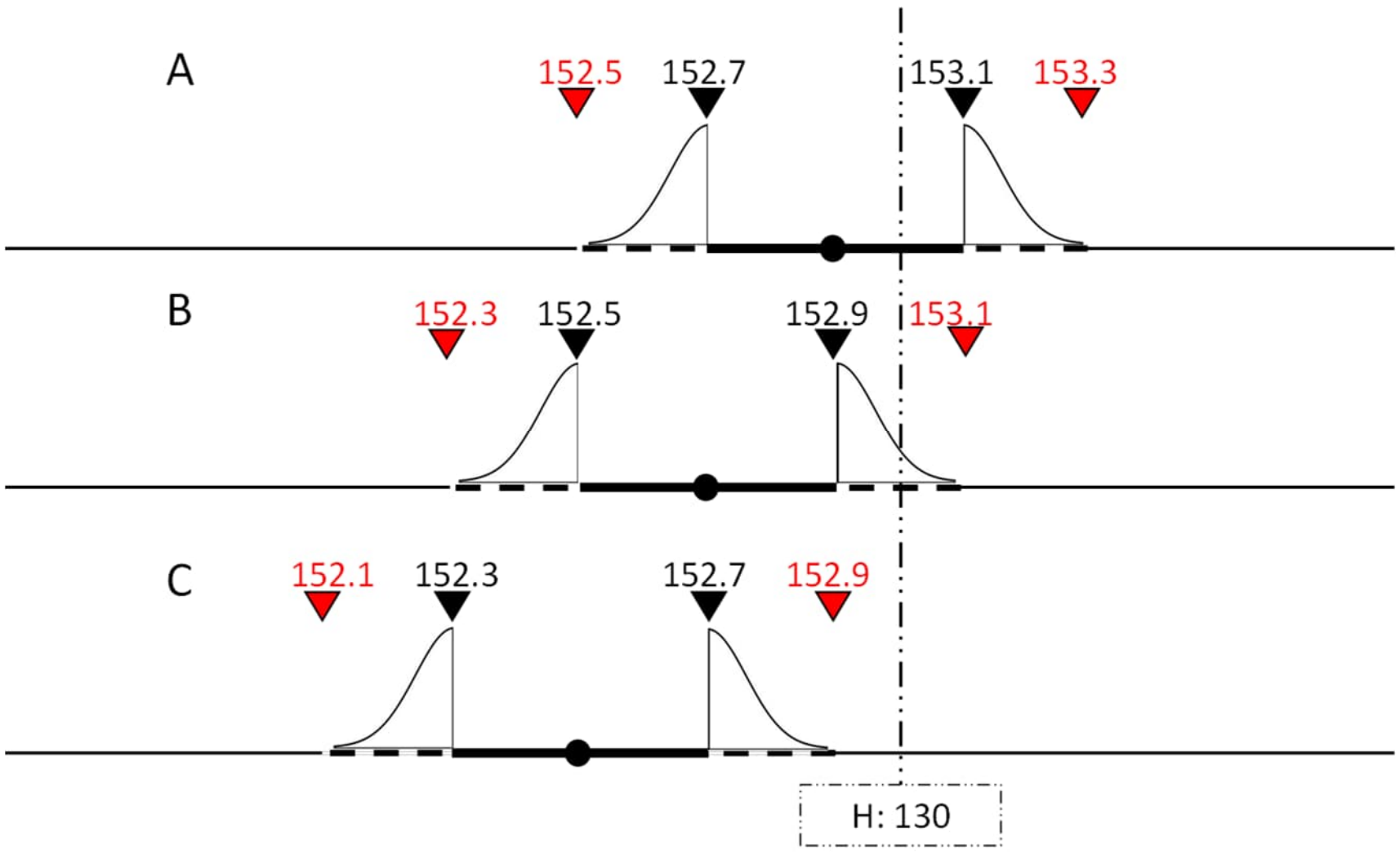

**Fig. 3.** Eira’s graphs emphasizing CI severity for arguing from error.

On the other hand, if remedial action is already being implemented to cool the system down, Jack should attend to the outer power interval to determine when the system has safely returned to an acceptable temperature for work to resume. The estimated power of the procedure is such that it provides a strong inference regarding safe clearance from the $152.9^o$ F threshold Jack set for himself.

Notice again that a displayed mean $\bar{x} = 152.9$ would still be misleading in this case, but for different inferential reasons. For Jack to infer whether $H: \mu = 153$ has been safely cleared, he must entertain the different scenarios that can explain such a value within the capabilities of the probing procedure. In one scenario (Fig. 4B), he could take the displayed mean as the true water temperature ($\bar{x}$ = 152.9 [95% CI: $SEV_{CI97.5}$ {152.7, 153.1}]), although this is already a bad case given that the probe’s margin of error crosses the threshold, thus subsequent measurements may return a higher temperature and trigger the alarm. The worst-case scenario is that in which the displayed value is the lower bound of the probing procedure’s confidence interval (Fig. 4A), as it would likely revert to its true temperature $\bar{x}$ = 153.1 [95% CI: $SEV_{CI97.5}$ {152.9, 153.3}] rather quickly, also triggering the alarm. The best-case scenario would be that in which the displayed value is the upper bound of the probing procedure’s confidence interval (Fig. 4.C), and the true water temperature is $\bar{x}$ = 152.7 [95% CI: $SEV_{CI97.5}$ {152.5, 152.9}]. As far as Jack is concerned, however, any displayed $\bar{x}$ = 152.9 could not reliably disambiguate between those three scenarios—two of which lead to a plant shutdown—therefore, a better signal is needed.

Scenario 4.C already hints at what such a better signal may be: Should Jack heed it and rely on $\bar{x}$ = 152.7, instead? Not quite, for there would still be insufficient disambiguation between $\bar{x}$ = 152.7 being the mean of the latter interval (Fig. 4.C) and its being the lower bound of the former interval (Fig. 4.B). For the strongest warrant, Jack needs a signal from further down the parameter space, namely $\bar{x}$ = 152.5 [95% CI: $SEV_{CI97.5}$ {152.3, 152.7}, $SEV_{PI97.5}$ {152.1, 152.9}], which suffices to ensure that any displayed $\bar{x}$ = 152.7 is, at most, the upper bound of the interval. In doing so, Jack can infer that, were the probe to measure—within the margin of error—a more extreme 152.7º F rather than a true 152.5º F, its 95% CI still provides a reliable signal that the threshold $H$: $\mu$ = 152.9 has been safely cleared (consequently, so has $H$: $\mu$ = 153). Of course, inferences get easier when looking at the PI regions, as this is precisely what the power interval (PI = Upper Bound + MoE) warrants.

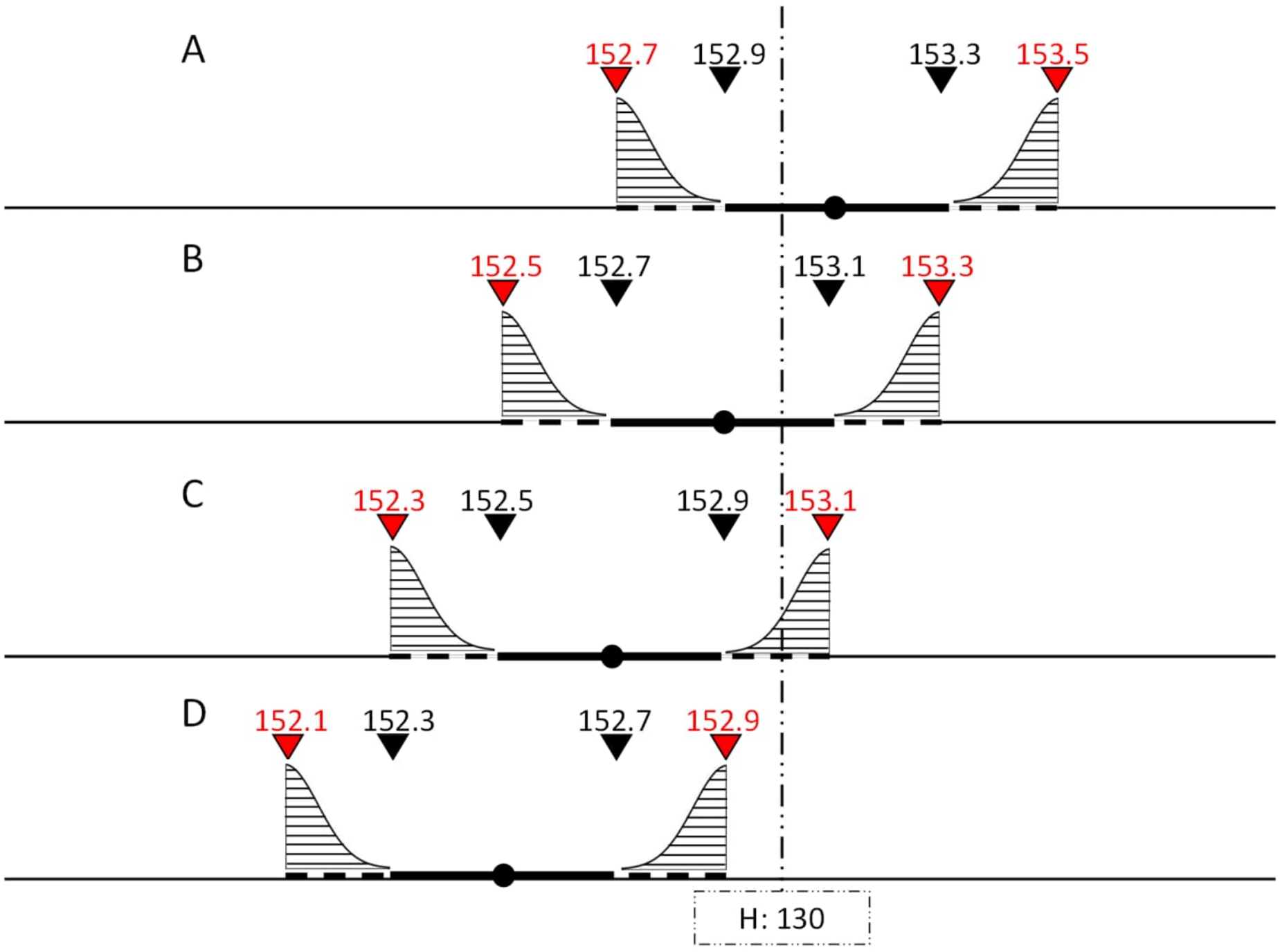

**Fig. 4.** Saddle graphs emphasizing PI severity for arguing from power.

The main difference between the two intervals is that, whereas the probing procedure may be highly reliable at sampling the water and capturing its true temperature within the margin of error, it offers less of a buffer against Type II errors when evaluating temperature thresholds of particular interest. In the latter case, the PI helps by warranting the absence of such errors, combining the probing capabilities of the procedure (low Type I error) with the external thresholds we wish to avoid (low Type II error). This works because the goal is to avoid inferential errors regarding a particular temperature threshold while still using the same probing tool. Ultimately, the question is not just what the true temperature may be or whether we can trust the tool’s reliability to capture it, but whether important inferential errors can be avoided when using that tool.

After the work is finished, Jack is tasked with writing a final technical report, and he may prefer to compute the severity curves of all temperatures observed following Mayo’s approach. In the interim, however, the CI and PI shall allow him to draw straightforward, sound inferences from the data at hand.

Of note in this example is that the initial normal operating thresholds set by the water plant carry little relevance on this extraordinary day: $H_0 = 150^{o}$ F as a safe temperature is irrelevant because reaching it is unsafe for the integrity of the valve. On the other hand, $H_1 = 153^{o}$ F is relevant, yet only incidentally so: it is more of an inconvenience than a maintenance-safety hazard—indeed, elevated temperatures may not compromise valve safety, whereas maintenance might finish more quickly if the plant were shut down. In both cases, different thresholds are momentarily in place: $H_{\text{L}}$: $151.1^{o}$ F at the lower bound—to prevent valve damage, incorporating a margin of safety—and $H_{\text{U}}$: $152.9^{o}$ F at the upper bound—to prevent system shutdown, also with a margin of safety. The water plant will revert to its normal operating thresholds once maintenance is complete. In sum, all hypotheses are merely data points to be evaluated as lying inside or outside the corresponding intervals, becoming hypotheses only when relevant, and receiving severe warrants from the comprehensive confidence procedure.

## 4. Conclusions

Mayo’s severity framework operates within a more traditional frequentist approach to testing, even when using confidence intervals: it identifies a null hypothesis against which to test the observed result, determines whether the test is statistically significant in order to select which tail to use for severity assessments, and computes the $z$-scores for the differences between the observed result and several alternative claims—which also tends to restrict assessments to the normal distribution, at least in her examples. From the tail probabilities of the corresponding $z$-scores, we then learn the varying degrees of severity warranted by the different claims. We may learn, for example, that a significant result rejecting the main (null) claim that the population mean is less than or equal to 150 [$H_{\text{M}}$: $\mu \leq 150$; $\overline{x} = 152$, $z = 2$, $N(150, 10)$, $n = 100$] permits alternative inferences such as $\mu \nless 151$ with severity = 84%, $\mu \nless 150$ with severity = 97%, and $\mu \nless 149$ with severity = 99.9%. Likewise, a nonsignificant result that fails to reject that main claim [$H_{\text{M}}$: $\mu \leq 150$; $\overline{x} = 151$, $z = 1$, $N(150, 10)$, $n = 100$] permits alternative inferences such as $\mu \ngtr 152$ with severity = 84% and $\mu \ngtr 153$ with severity = 97% (Mayo, 2018).

The CI-based severity assessment proposed here can warrant comparable inferences with exact coverage while evaluating both tails of the CI simultaneously. For example, the same significant result ($\overline{x} = 152$) replicates the severity assessment $\mu \nless 151$ with a 68.25% CI [$SEV_{CI84}$ {151, 153}], $\mu \nless 150$ with a 95.45% CI [$SEV_{CI97}$ {150, 154}], and $\mu \nless 149$ with a 99.73% CI [$SEV_{CI99.9}$ {149, 155}], indicating both that their lower bounds clear the stated claims, and that claims rejecting smaller effects will be warranted with stronger severity. The same holds for the nonsignificant result ($\overline{x} = 151$), which replicates the severity assessments $\mu \ngtr 152$ with a 68.25% CI [$SEV_{CI84}$ {150, 152}], and $\mu \ngtr 153$ with a 95.45% CI [$SEV_{CI97}$ {149, 153}].

However, such calculations are not the real value of using the CI heuristic, as the heuristic would be redundant if the sole purpose were to replicate Mayo’s results. Instead, its real value lies in providing a comprehensive procedure that covers a broader range of inferences and enables us to pose a different set of questions: first of all, which claims—whether outside or inside the CI, and irrespective of tail—are warranted with the observed data at a given level of severity?

Up to this point, we could warrant with severity only the exclusion of hypotheses lying outside the CI. Moving forward, using the same procedure and data, we can generate the PIs that warrant the CI itself, allowing us to infer the CI by exclusion from those PIs—that is, via a double-negation elimination of its *modus tollens* antecedent. Let us obtain $\overline{x} = 152$ with a smaller sample size [$\overline{x} = 152$, $N(150, 10)$, $n = 10$]. The warranted claims arising from the data are that, with 90% severity, we can reject all hypotheses outside the interval as inconsistent with the observed result, and perhaps even detach the inference that $\mu \nless 148$ or $\mu \ngtr 156$ [80% CI: $SEV_{CI90}$ {147.95, 156.05}, $SEV_{PI90}$ {143.89, 160.12}]. With PIs in place, we can now substantiate further claims as a second-order inference based on the estimated hypotheses; we can weakly warrant the claim that the population mean lies between $\mu = 148$ and $\mu = 156$, and strongly warrant that it is neither less than $\mu = 143$ nor greater than $\mu = 160$ (Fig. 5A). With 99% severity, we can be more stringent and weakly warrant that the population mean is above $\mu = 144$, while strongly warranting that it is not below $\mu = 137$ [98% CI: $SEV_{CI99}$ {144.64, 159.36}, $SEV_{PI99}$ {137.28, 166.71}] (Fig. 5B). (Note that we may simply report single bounds where appropriate, as we are reporting severity rather than full confidence or power intervals.)

Consequently, we can examine the parameter space and frame our claims in the most meaningful terms using weak or strong severity. As is traditionally done, we can look outward from the probative capabilities of the CI and reject claims outside the interval—treating them as unlikely to have produced the observed result or, as Mayo would put it, reasoning that if such hypotheses were true, they would have a higher probability of generating results more consistent with themselves than the one observed. We can now also look inside the interval and defend the hypotheses it contains not merely as plausible, but as warranted by the alternative probative capabilities of the same procedure, calibrated by the degree of power it provides. And for narrower assessments of specific pairs of claims, we can always fall back on Mayo’s severity curves.

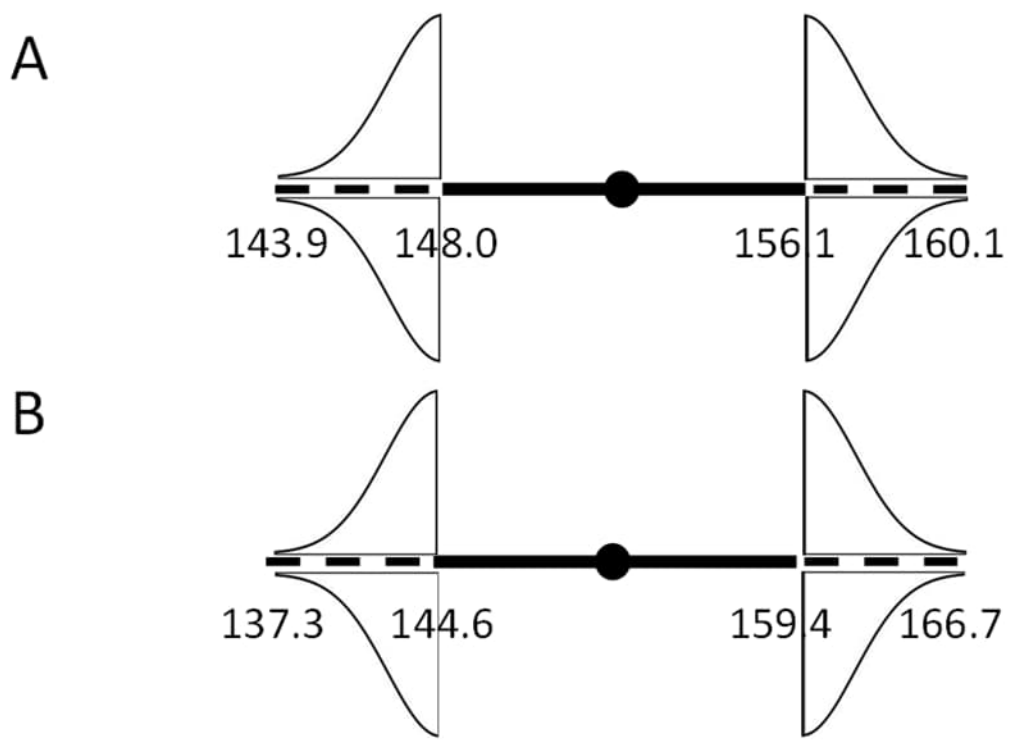

**Fig. 5.** Kisses graphs emphasizing CI severity for arguing from error.

Secondly, the full confidence procedure opens up the opportunity to extend severity assessments to distributions other than the normal, whether symmetric (e.g., Student’s *t*-distribution) or asymmetric (e.g., the $\chi^2$ distribution), and whether parametric or nonparametric (e.g., bootstrap intervals). For example, the same observed data would yield slightly wider estimates when using the *t*-distribution [$\overline{x} = 152$, $T(150, 10)$, $n = 10$, $df = 9$], supporting the claims that the data warrant $\mu \nless 147$ or $\mu \ngtr 156$, while the CI itself is weakly warranted *post hoc* to lie between $\mu = 147$ and $\mu = 156$, and strongly warranted—with 90% severity—to be neither smaller than $\mu = 143$ nor larger than $\mu = 160$ [80% CI: $SEV_{CI90}$ {147.63, 156.37}, $SEV_{PI90}$ {143.25, 160.75}]; and—with 99% severity—that it is neither smaller than $\mu = 134$ nor larger than $\mu = 169$ [98% CI: $SEV_{CI99}$ {143.08, 160.92}, $SEV_{PI99}$ {134.16, 169.84}].

Thirdly, the full confidence procedure allows us to bypass the need for standardized effect sizes, null hypotheses, and the conundrum of statistical significance, without denying their use when required (e.g., Lakens et al., 2018; Trafimow et al., 2018; Hurlbert, Levine, & Utts, 2019; Amrhein, Greenland, & McShane, 2019). Let us obtain $\overline{x} = 151$ from a measure on a sample of 100 participants drawn from a normal population with $\mu = 150$ [$H_M$: $\mu \leq 150$; $\overline{x} = 151$, $N(150, 10)$, $n = 100$]. The 80% CI [$SEV_{CI90}$ {149.72, 152.28}, $SEV_{PI90}$ {148.44, 153.56}] indicates that the sample statistic is not far from the known population parameter; indeed, we may be tempted to claim that our sample estimates the population mean to be neither much smaller than $\mu = 150$ nor much larger than $\mu = 152$, inferring—by the absence of statistical significance—that the sample is representative of the known population.

However, such an inference would be at most weakly warranted, and ‘luckily’ so, because it attempts to warrant the CI itself (and its contents) with the wrong probative argument—albeit one that, incidentally, also yields weak power ($1 - \beta = 0.5$). Indeed, the nature of the question has shifted from warranting inferences via the sampling procedure (CI = $\bar{x}$ ± MoE) to the need to warrant a low Type II error against a hypothesis we wish to capture ($H_1 = H_0$). Thus, we must consider the severity of the power interval—put differently, we are asking whether the hypothesis that the CI does not reject is also warranted against an alternative hypothesis outside that interval. Examining the PI, we can warrant with 90% severity that the estimated parameter range is neither much smaller than $\mu = 148$ nor much larger than $\mu = 153$, and thereby infer that it matches well the known population parameter (Fig. 6A). Accordingly, whether the result is significant or nonsignificant and whether a null hypothesis is retained or rejected need not enter our inferred claims.

Fourthly, severity assessments based on the confidence procedure also assist in planning future research. For example, suppose a pilot study yields $\bar{x} = 151$ [$H_M$: $\mu \leq 150$; $\bar{x} = 151$, $N(150, 10)$, $n = 10$], which is not statistically significant (80% CI [$SEV_{CI90}$ {146.95, 155.05}, $SEV_{PI90}$ {142.89, 159.11}], Fig. 6B). However, we are seeking a significant result for hassle-free publication and wish to keep such an effect outside the CI in the full study; we thus run a desktop simulation and calculate that varying the sample size would capture that difference as a statistically significant result—assuming the observed statistic repeats in future work.

With fifty times the pilot sample size ($n = 500$), we could obtain a statistically significant result, as the CI just clears $\mu = 150$ (80% CI [$SEV_{CI90}$ {150.43, 151.57}, $SEV_{PI90}$ {149.85, 152.15}]), although the severity assessment of the CI warrants only the claim that the parameter is not smaller than $\mu = 150.4$, a rather trivial difference regardless of statistical significance. As noted earlier, however, the nature of the question has shifted from the warrant provided by the procedure—a low Type I error—to how to warrant the hypothesis of interest using such a procedure—high power. From the PI perspective, therefore, we cannot surely claim to have cleared that $H_0$ with strong warrant, for strong severity indicates that $\mu = 150$ can still yield $x = 151$ as an extreme result (Fig. 6C). When we increase the pilot sample size one hundredfold ($n = 1,000$), we may not only obtain the coveted significant result but also strong warrant that, were $\mu = 150$ true, it would not yield $x = 151$ as likely in that hypothetical future study (80% CI [$SEV_{CI90}$ {150.59, 151.41}, $SEV_{PI90}$ {150.19, 151.81}], Fig. 6D).

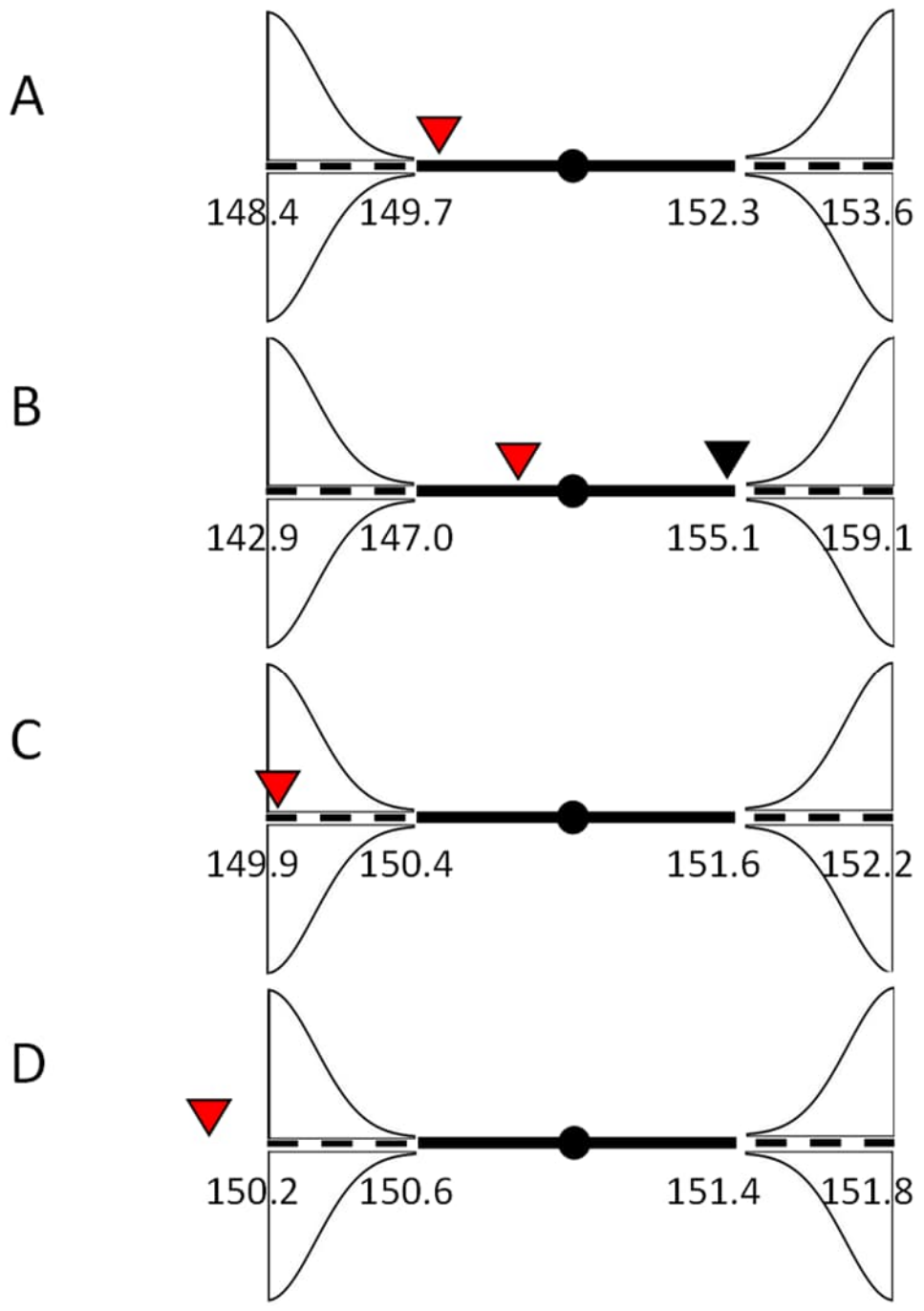

**Fig. 6.** Butterfly graphs emphasizing PI severity for arguing from power.

On the other hand, these planning opportunities extend to hypotheses within the CI itself. Suppose we use the same pilot-study data to evaluate the viability of the project against an effect not far from $\mu = 155$ [$H_M$: $\mu = 155$; $\overline{x} = 151$, $N(155, 10)$, $n = 10$]. Even with these provisional results, the CI severity assessment already flags important claims we might miss in the full study, indicating we have largely missed that target effect despite the generous width of the interval resulting from the small sample size (80% CI [$\text{SEV}_{\text{CI90}}$ {146.95, 155.05}, $\text{SEV}_{\text{PI90}}$ {142.89, 159.11}], Fig. 6B). The PI, however, indicates that the effect may not be as extreme as $\mu = 159$, which is somewhat reassuring—although larger sample sizes already signal that they would completely miss $\mu = 155$ (Fig. 6C, Fig. 6D). We can now proceed in two ways: we could run the full study and either hope for a future result closer to $\overline{x} = 155$ or pray that the larger sample size of the study proper does not shrink the margin of error so as to produce a statistically significant result—we might even decide to recruit a very small sample, similar in size to the pilot study’s, even if the research ended up being BENT. In this case, we prioritize statistical significance over practical importance.

Alternatively, we could learn from the observed data that the intervention, as currently designed, may be insufficient to capture the target effect; accordingly, the intervention requires either reformulation before proceeding to the full study—such as a stronger dose, a longer treatment, or a more targeted population—or abandonment altogether. In this case, we manage practical importance, whether by shifting the effect upward along the parameter space—which would also shift future CIs and PIs—or by stopping the research project altogether, a decision more consistent with severity testing than the manipulation of statistical significance through an underpowered sampling procedure.

In summary, the use of a full-fledged confidence procedure can be instantiated from empirical data to provide reliable severity assessments. Such assessments cover the probative capabilities of the procedure to reject effects inconsistent with the observed data; they also cover further warrants against Type II errors when our focus shifts toward evaluating hypotheses, whether inside or outside the confidence interval. It may also prove to be easier to adopt than a severity procedure built around hypothesis tests, subject to the caveats that one must bear in mind that the heuristic considers two one-tailed CIs rather than merely a two-tailed one, and that its scope is omnibus—warranting regions against one another within the parameter space—rather than warranting pairs of hypotheses piecemeal. This proposal, however, is no substitute for the assessment of severity curves, as Mayo does, and such an assessment may be especially beneficial for warrants regarding claims in the intermediate regions between confidence intervals and power intervals.